# In silico-trained lensless multi-core fiber endoscopy for label-free subcellular imaging

Tijue Wang[1,2,3,*], Jakob Dremel[1,2,3,*], Sven Richter[3,4], Tina Leonidou[4], Lidia Grosser[4], Witold Polanski[3,4], Achim Temme[4], Ortrud Uckermann[4], Ilker Eyüpoglu[4], Robert Kuschmierz[1,2,3,*], Jürgen W. Czarske[1,2,3,5,6,*]

[1]Laboratory of Measurement and Sensor System Techniques, TU Dresden, Dresden, Germany
[2]Competence Center BIOLAS, TU Dresden, Dresden, Germany
[3]Else Kröner Fresenius Center for Digital Health, TU Dresden, Germany
[4]Department of Neurosurgery, University Hospital Carl Gustav Carus, TU Dresden, Dresden, Germany
[5]Excellence Cluster Physics of Life, TU Dresden, Dresden, Germany
[6]Faculty of Physics, School of Science, TU Dresden, Dresden, Germany

*Corresponding authors: tijue.wang@tu-dresden.de, jakob.dremel@tu-dresden.de, robert.kuschmierz@tu-dresden.de and juergen.czarske@tu-dresden.de.

**Abstract**: Label-free lensless fiber endoscopy offers minimally invasive imaging of deep tissue using endogenous contrast, but achieving high resolution intraoperatively remains challenging. The lack of a tractable, high-fidelity forward model of multi-core fiber (MCF) image formation ties learning-based reconstruction to experimental training data, constraining generalization to unseen tissue domains. Here we introduce FiBRE, a physics-encoded forward model calibrated once per fiber to capture heterogeneous per-core spatial responses without imposing a shared analytical form. By decoupling fiber-specific optical mapping from object prior learning, FiBRE enables FiBREncoder(+), a framework for entirely in silico reconstruction training. The network transfers directly to experimental measurements, resolving a 620 nm line width at a 29 fps reconstruction rate. FiBREncoder(+) achieves orders-of-magnitude higher output throughput than state-of-the-art lensless fiber endoscopes at comparable resolution, while maintaining long-term calibration stability. Within the calibrated imaging regime, the network reconstructs unseen brain tissue autofluorescence without retraining, revealing subcellular morphology consistent with confocal microscopy across high-grade glioma and non-tumor tissue, with H&E references. These advances open a path toward rapid, label-free intraoperative optical biopsy, while FiBRE provides a general simulation foundation for computational fiber optics.

# Introduction

Histopathological examination, complemented by molecular biomarker analysis, remains central to cancer diagnosis, but tissue excision and offline processing delay diagnosis (Fig. 1a). Intraoperative, label-free optical biopsy could provide histological information from endogenous tissue contrast in situ. Label-free imaging has shown diagnostic potential across cancers[1,2], but pathological interpretation requires resolving subcellular morphology[3] from weak endogenous signals.

Ultra-thin, flexible optical fibers provide minimally invasive access to confined sites in vivo. Lensless endoscopy with multi-core fibers (MCF) and multimode fibers (MMF) has enabled deep-brain imaging[4,5] and brought holography[6–8], wavefront shaping[5,9,10] and label-free imaging[9,11,12] to fiber probes. Label-free lensless fiber endoscopy could extend microscopic tissue assessment beyond conventional microscope access without distal lenses or exogenous labels (Fig. 1b). Resolving subcellular morphology from weak endogenous signals intraoperatively requires efficient signal collection, high throughput and calibration stability during operation.

Existing computational fiber-endoscopy strategies meet these requirements only in part. MMF wavefront shaping achieves submicron resolution[4,5,9,13] but requires perturbation-sensitive transmission matrix calibration and point scanning. Ptychographic MCF endoscopy achieves high-resolution (HR) imaging[14,15] through computationally intensive iterative reconstruction. Neither readily scales to video-rate imaging. Conventional MCF endoscopy supports real-time image acquisition[16,17], yet core-to-core spacing limits spatial resolution to several micrometers (Fig. 1c). Incoherent MCF imaging tolerates perturbations[18] and, combined with deep learning, supports fine detail reconstruction through fast feed-forward inference[19–21]. However, dependence on experimental training pairs constrains generalization beyond the training data domains. Decoupling fiber-specific optical mapping from object prior learning could eliminate this dependence, but requires a tractable, high-fidelity forward model for entirely in silico training and direct sim-to-real transfer.

Physical laws provide tractable forward models for holography[22–24], tomography[25] and phase retrieval[26–29], supporting physics-informed learning[30,31]. Existing MCF approximations[16,19] assume idealized, spatially invariant responses, whereas real MCFs exhibit heterogeneous per-core responses across thousands of cores, further affected by crosstalk and scattering. These approximations lack the fidelity needed for direct sim-to-real transfer. Reconstruction networks must therefore learn fiber-specific optical mappings and object priors from experimental training pairs, tying learning to tissue availability and hindering scalable deployment to unseen samples.

Here we introduce fiber bundle with spatial response estimation (FiBRE), a physics-encoded forward model calibrated once per fiber to reproduce experimental measurements. FiBRE models heterogeneous per-core spatial responses without imposing a shared analytical form and supports cross-fiber adaptability through recalibration. By decoupling the MCF optical mapping from object prior learning, FiBRE enables FiBREncoder(+), a framework for entirely in silico reconstruction training (Fig. 1d). The FiBREncoder+ network directly reconstructs experimental measurements at 29 fps, resolving a 620 nm line width over a $276.5 \times 276.5\ \mu m^2$ field of view. To our knowledge, FiBREncoder(+) is the first lensless fiber endoscope to achieve video-rate reconstruction at this resolution (Fig. 1e). We demonstrate calibration reuse after 100 days and generalization to unseen human brain tumor tissue through label-free imaging (Fig. 1f). Without tissue-specific retraining, the autofluorescence reconstructions reveal subcellular morphology consistent with confocal microscopy, with hematoxylin and eosin (H&E) staining providing histological references. Through tissue-independent reconstruction training, lensless FiBREncoder(+) endoscopy opens a path toward rapid, label-free intraoperative optical biopsy. FiBRE provides a general forward model for computational fiber optics and endoscopy.

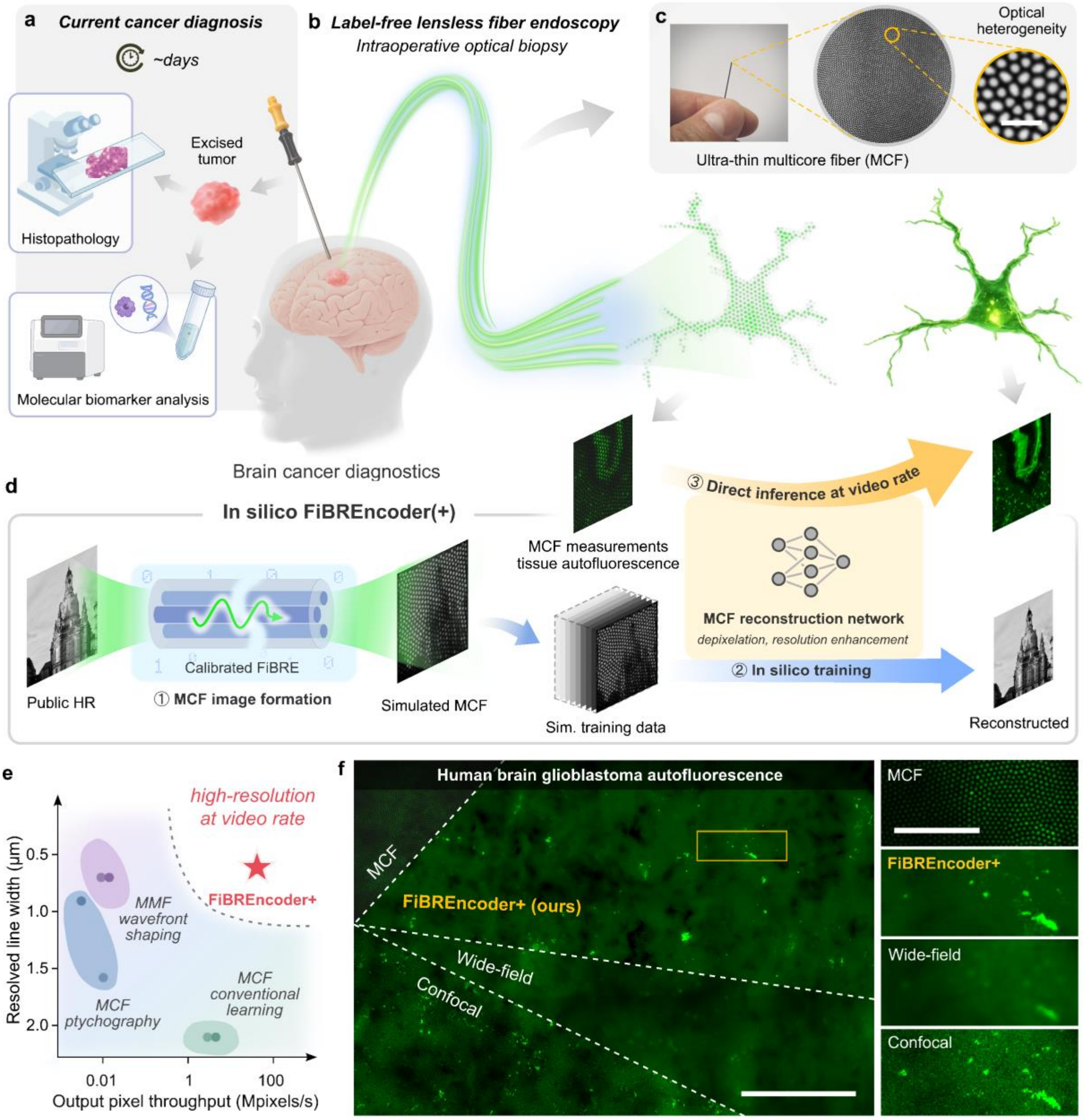

**Fig. 1 | Overall concept of FiBREncoder(+) endoscopy.** **a**, Schematic of the conventional brain cancer diagnosis workflow, from tissue excision to histopathological processing and molecular analysis. **b**, Schematic of MCF-based lensless autofluorescence endoscopy of brain tumor tissue toward intraoperative diagnosis. **c**, Photograph (left) and microscopic image of the proximal fiber facet (right) of an ultra-thin 30,000-core MCF (diameter, 0.65 mm). **d**, Schematic of FiBREncoder(+). FiBRE, a physical forward model calibrated once, simulates MCF images from public HR images for entirely in silico training of reconstruction networks. FiBREncoder uses a single frame, whereas FiBREncoder+ combines multiple frames using spatiotemporal priors (STeP). Both directly reconstruct experimental MCF autofluorescence measurements without retraining. Supplementary Video 1 animates the framework. **e**, State-of-the-art lensless fiber endoscopy approaches are limited in either resolution or output pixel throughput. FiBREncoder+ combines high resolution and high throughput, with calibration reuse demonstrated after 100 days. **f**, Human glioblastoma autofluorescence imaging. Raw MCF measurements, FiBREncoder+ endoscopy reconstruction,

wide-field microscopy and confocal microscopy are shown for comparison. FiBREncoder+ resolves dense micron-scale punctate autofluorescence more clearly than wide-field microscopy, with morphological features consistent with confocal microscopy. Scale bar, 200 μm (**f**), 50 μm (insets in **f**), 10 μm (inset in **c**).

# Results

## High-fidelity simulation of MCF imaging via one-time calibration

To disentangle fiber-specific image formation from object priors in reconstruction learning, we developed FiBRE, a differentiable forward model that explicitly encodes the physics in MCF image formation, including multi-core structure and per-core light transport (Fig. 2a). Each core forms a distinct light transport channel from the distal object to the proximal imaging plane. Fiber-intrinsic spatial responses vary across cores and predominantly govern image formation under a fixed imaging regime. Under incoherent imaging within a specified detection band, FiBRE parameterizes per-core spatial responses as differentiable variables without prescribing a common closed-form analytical function. These variables are jointly estimated through one-time calibration (Fig. 2b,d and Supplementary Note 1). Two auxiliary modules capture residual imaging effects to refine simulation fidelity. The complete FiBRE image formation model is

$$\mathbf{x} = \sum_{i=1}^{N} \mathbf{P}^{(i)} \tilde{\boldsymbol{\varphi}}_{\text{out}}^{(i)} \left[ \left( \tilde{\boldsymbol{\varphi}}_{\text{in}}^{(i)} \right)^{\top} \mathbf{E}^{(i)} \mathbf{y} + c_{\text{xt}}^{(i)} (\mathbf{q}(\mathbf{y})) \right] + \mathbf{c}_{\text{clad}}(\mathbf{y}) \tag{1}$$

Here, $\mathbf{x}$ denotes the simulated MCF image and $\mathbf{y}$ the input object. For each of the $N$ cores, $\tilde{\boldsymbol{\varphi}}_{\text{in}}^{(i)}$ and $\tilde{\boldsymbol{\varphi}}_{\text{out}}^{(i)}$ describe the effective in-coupling and out-coupling spatial responses, respectively, under the calibrated imaging regime. The operator $\mathbf{E}^{(i)}$ and its adjoint $\mathbf{P}^{(i)}$ map between the global image grid and the masked per-core local patches. The vector $\mathbf{q}(\mathbf{y})$ contains the uncoupled baseline proximal per-core powers. $c_{\text{xt}}^{(i)}$ and $\mathbf{c}_{\text{clad}}$ represent per-core power and cladding scattering corrections, respectively (Supplementary Note 2). Once calibrated, FiBRE simulates different input objects with fixed parameters under the same imaging regime. Setting both corrections to zero gives the linear model $\mathbf{x} = \mathbf{A}\mathbf{y}$, where $\mathbf{A} := \sum_{i=1}^{N} \mathbf{P}^{(i)} \tilde{\boldsymbol{\varphi}}_{\text{out}}^{(i)} \left( \tilde{\boldsymbol{\varphi}}_{\text{in}}^{(i)} \right)^{\top} \mathbf{E}^{(i)}$. Assigning identical fixed Gaussian responses to all cores while retaining the detected core arrangement yields the improved idealized model[32]. Additionally imposing a regular hexagonal core arrangement recovers the idealized model[16,19]. Eq. 1 encompasses both idealized models as special cases within a general forward formulation. The two idealized models serve as simulation baselines (Supplementary Note 3).

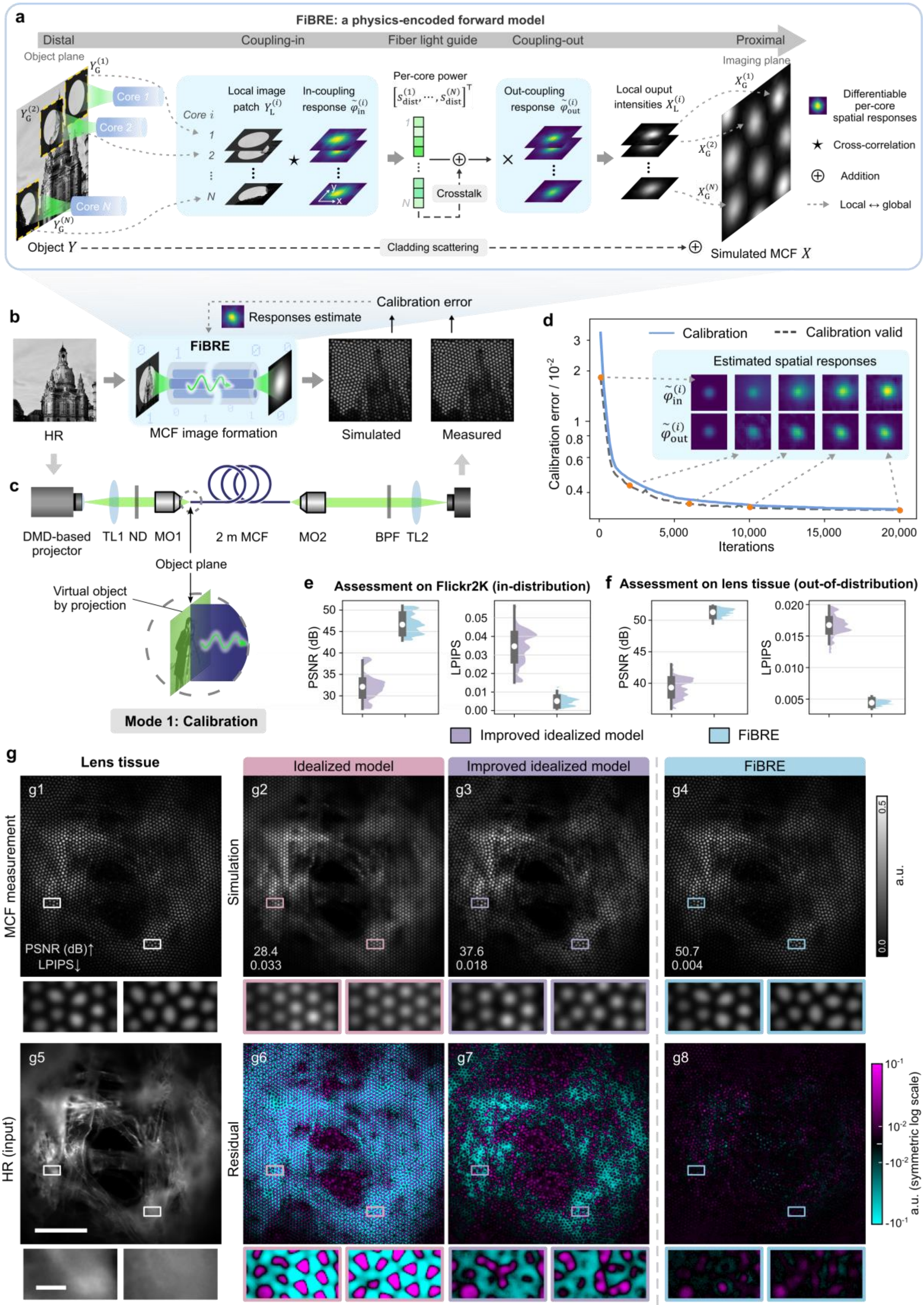

**Fig. 2 | Physics-encoded modeling of MCF image formation with FiBRE. a**, Schematic of the FiBRE architecture. FiBRE encodes the physics of MCF image formation, including its multi-core

structure and light transport, using differentiable per-core spatial responses. **b**, FiBRE parameter calibration using paired HR images from public datasets and MCF measurements acquired using the setup in **c**. **c**, Optical setup for calibration (mode 1), with a digital micromirror device (DMD) and distal relay optics projecting HR images onto the distal facet of a 2 m-long MCF. TL, tube lens; ND, neutral density filter; MO, microscope objective; BPF, bandpass filter; CAM, camera. **d**, Calibration error during joint parameter optimization for approximately 7,500 cores. Inset, representative calibrated effective input and output spatial responses at the distal and proximal facets, respectively. **e**,**f**, Simulation fidelity on the in-distribution Flickr2K (**e**) and out-of-distribution lens tissue (**f**) test sets using mode 1 in **c**. Violin plots show peak signal-to-noise ratio (PSNR) and learned perceptual image patch similarity (LPIPS) for the improved idealized model and calibrated FiBRE, evaluated against experimental MCF measurements (n = 50 images per test set). Higher PSNR (↑) and lower LPIPS (↓) indicate better simulation fidelity. Center points, medians; box limits, interquartile range; whiskers, 1.5× interquartile range. **g**, Representative simulations of lens tissue. g1, experimental MCF measurement; g2-g4, simulations using the idealized model, improved idealized model and calibrated FiBRE, respectively. Both idealized models use identical Gaussian responses, with regular hexagonal (g2) or detected (g3) core arrangements. g5, HR input for g2-g4; g6-g8, corresponding residual maps relative to g1. Insets, enlarged views of boxed regions. Scale bar, 50 µm (**g**), 5 µm (insets in **g**).

We calibrated FiBRE for a 2 m-long Fujikura MCF selected for its low background fluorescence under the tissue autofluorescence imaging conditions. This heterogeneous fiber has a highly disordered core arrangement and spatially varying optical responses. The system was subsequently reconfigured for lensless near-field imaging and epi-(auto)fluorescence endoscopy. In calibration mode, a digital micromirror device (DMD) projected HR images from public datasets onto the distal MCF facet (Fig. 2c). Corresponding MCF images were acquired by the proximal camera through a 525/45 nm bandpass filter (Methods, Extended Data Fig. 1 and Supplementary Video 2). Using these calibration data pairs, we jointly optimized FiBRE parameters to minimize the error between simulations and MCF measurements (Fig. 2d). The calibrated responses captured per-core optical heterogeneity and shifts in their effective centers, reflecting sub-pixel positioning discrepancies (Fig. 2d insets, Supplementary Fig. 1, and Supplementary Video 3).

With all calibrated parameters fixed, we assessed FiBRE simulation fidelity on DMD-projected images unseen during calibration (Methods and Extended Data Fig. 1b). The test sets comprised held-out in-distribution images and out-of-distribution lens tissue images. FiBRE substantially outperformed the improved idealized model on both test sets in peak signal-to-noise ratio (PSNR) and learned perceptual image patch similarity (LPIPS) (Fig. 2e,f). Accounting for the detected core arrangement alone was therefore insufficient. For the representative lens tissue image, residual errors decreased from the idealized model to the improved idealized model and were smallest with FiBRE (Fig. 2g). These gains are consistent with FiBRE’s representation of heterogeneous per-core spatial responses and sub-pixel positioning offsets (Fig. 2d,g, insets). Per-core light transport provided the dominant intensity contribution, with only minor contributions from auxiliary corrections (Supplementary Note 2). These results demonstrate object-independent forward simulation with fixed calibrated parameters.

We tested the same FiBRE architecture on a structurally distinct homogeneous MCF with a regular hexagonal core arrangement and relatively uniform per-core spatial responses (Extended Data Fig. 2a). Re-estimating only the fiber-specific parameters, with the architecture and calibration pipeline unchanged, yielded similarly high simulation fidelity (Supplementary Fig. 2). FiBRE thus provides a general forward model of MCF image formation that separates common physics from fiber-specific optical properties, enabling cross-fiber adaptability. The fixed optical mapping can be reused across unseen objects, providing a foundation for entirely in silico reconstruction learning without target-domain experimental training data.

## Submicron, video-rate MCF image reconstruction via entirely in silico training

We introduce FiBREncoder(+), a framework for entirely in silico training of MCF reconstruction networks using FiBRE-simulated data (Fig. 3a). The calibrated FiBRE acts as a fixed physical encoder, while a trainable decoder reconstructs the underlying object, decoupling fiber-specific optical mapping from object prior learning. FiBRE generates paired training data from public natural images, allowing training scale and object diversity to expand without further acquiring experimental data pairs. A U-Net[33] suppresses honeycomb pixelation, followed by a lightweight Vision Mamba[34] for high-resolution reconstruction (Extended Data Fig. 3b,c and Supplementary Note 4). FiBREncoder reconstructs from a single MCF image, whereas FiBREncoder+ incorporates spatiotemporal priors (STeP)[35–37] across adjacent frames acquired under sub-core object displacements. With the core arrangement fixed, sub-core displacements shift sampling locations relative to the object, providing complementary information across frame sequences (Extended Data Fig. 3a). FiBRE supports this co-design by simulating multi-frame training inputs with prescribed relative displacements and a common HR target, thereby eliminating the need for experimental acquisition of each training object. For inference on experimental samples, sub-core displacements were implemented by digital pre-shifting in projection imaging or stage translation in near-field imaging (Methods). We assessed sim-to-real transfer on the same projected in- and out-of-distribution test sets, applying the network inference to experimental MCF measurements without retraining or fine-tuning. Corresponding HR images served as references.

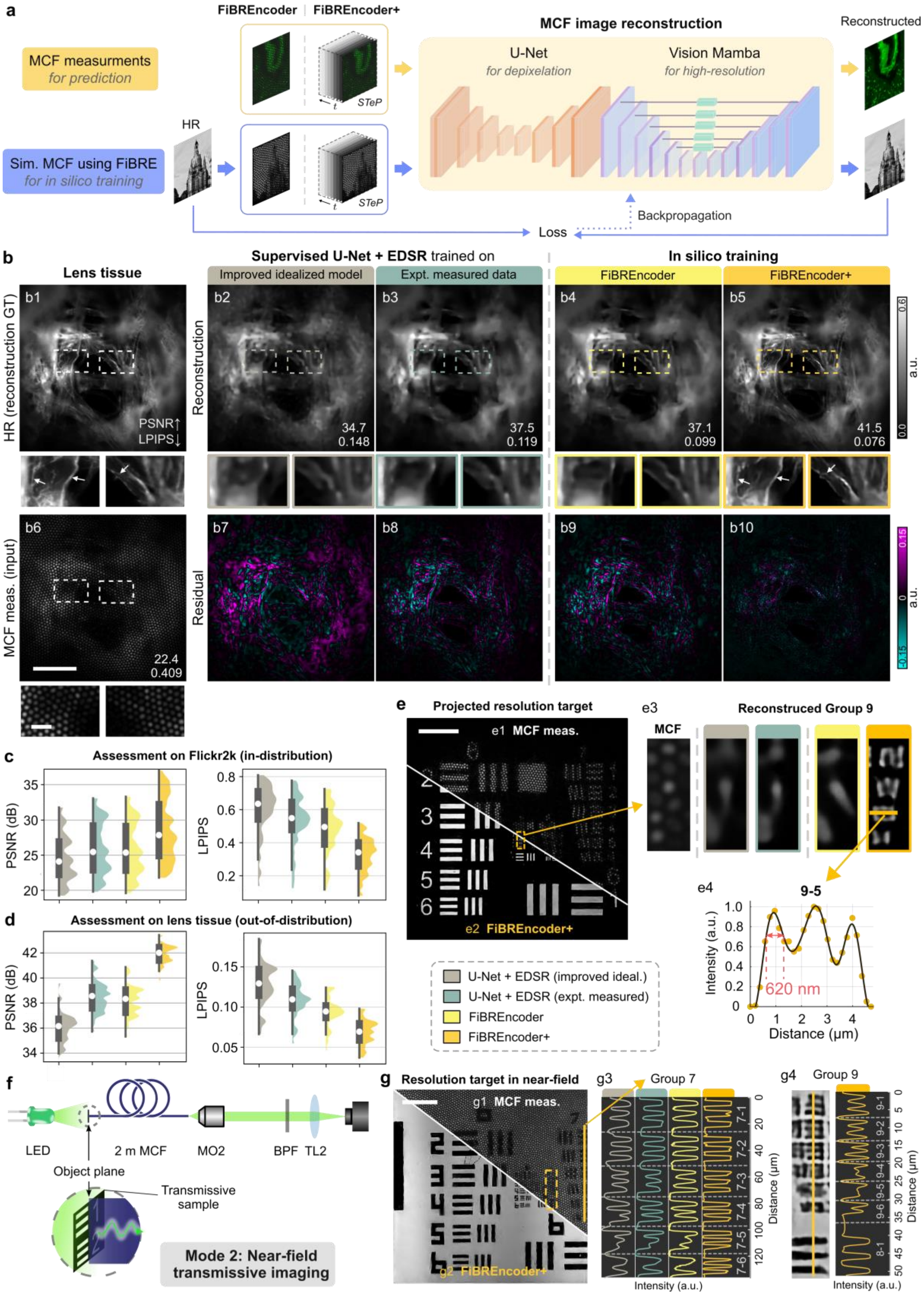

**Fig. 3 | In silico-trained MCF reconstruction with FiBREncoder(+). a**, FiBREncoder(+) framework. FiBRE maps public HR images to simulated MCF measurements, forming paired data for entirely in silico training. FiBREncoder reconstructs from a single frame, whereas FiBREncoder+

incorporates STeP across sub-core-displaced frames. The trained networks reconstruct objects from experimental MCF measurements without retraining or fine-tuning. **b**, Representative reconstructions of an out-of-distribution lens tissue image acquired using mode 1 (Fig. 2c). b1, HR reference; b2,b3, U-Net + EDSR reconstructions trained on data simulated by the improved idealized model and acquired experimentally, respectively; b4,b5, FiBREncoder and FiBREncoder+ reconstructions; b6, representative MCF measurement for inference input; b7-b10, residual maps of b2-b5 relative to b1. Insets, enlarged views of boxed regions. **c**,**d**, Reconstruction performance on the in-distribution Flickr2K (**c**) and out-of-distribution lens tissue (**d**) test sets using mode 1 (Fig. 2c). Violin plots show PSNR (↑) and LPIPS (↓) for the methods in b2–b5, evaluated against HR references (n = 50 images per test set). Center points, medians; box limits, interquartile range; whiskers, 1.5× interquartile range. **e**, Reconstruction of a DMD-projected resolution target pattern matching the dimensions of its physical counterpart at the distal fiber facet. e1, representative MCF measurement input; e2, FiBREncoder+ reconstruction; e3, enlarged views of the boxed region for the MCF measurement and the methods in b2-b5; e4, normalized intensity profiles along the yellow line in e3. **f**, Optical setup for lensless near-field transmission imaging (mode 2), with distal LED illumination, a 525/45 nm BPF, and the object in contact with the distal fiber facet. **g**, Reconstruction of a physical resolution target using mode 2 in **f**. g1, representative MCF measurement input; g2, FiBREncoder+ reconstruction; g3, normalized intensity profiles across the Group 7 patterns along the yellow line in g1, compared across the methods in b2-b5; g4, enlarged view of the boxed region in g2 with normalized intensity profiles across the Group 9 patterns. FiBREncoder+ reconstructions use the corresponding complete multi-frame STeP sequences. Scale bars, 50 μm (**b**,**e**,**g**), 10 μm (insets in **b**).

Two reconstruction baselines used the same U-Net + EDSR architecture[19], trained on either improved idealized simulations or experimental measurements (Supplementary Note 4). The improved idealized simulations visually resembled MCF measurements (Fig. 2g3), but the resulting reconstruction network produced pronounced artifacts, revealing consequential simulation errors (Fig. 3b2). FiBREncoder avoided these artifacts and matched the measurement-trained network baseline in PSNR and LPIPS (Fig. 3c), demonstrating direct sim-to-real transfer for reconstruction. This agreement persisted on out-of-distribution lens tissue images, supporting generalization to unseen object structures (Fig. 3d). The same in silico training pipeline, using FiBRE separately calibrated for the homogeneous MCF, yielded comparable experimental reconstruction performance (Supplementary Fig. 3 and Supplementary Note 5). These results establish a basis for extending FiBREncoder(+) to unseen biological samples without sample-specific experimental training data.

FiBREncoder and the measurement-trained network performed comparably, consistent with the single-frame core sampling information limit[19,20,32] established by rank analysis (Supplementary Note 1). To address this limit, FiBREncoder+ decodes multiple frames through STeP acquisition-reconstruction co-design, using FiBRE-simulated sequences for training and acquired sequences for inference. FiBREncoder+ resolved finer lens tissue microfibril bundles (Fig. 3b5, inset) that remained unresolved by single-frame methods, while improving PSNR and LPIPS across both test sets (Fig. 3c,d). Comparisons of in-distribution reconstructions and Fourier spectra with HR references further supported its improved recovery of high spatial frequency content relative to single-frame methods (Extended Data Fig. 3d-f).

We assessed the spatial resolution of FiBREncoder(+) in two complementary imaging configurations. First, the DMD projected a resolution target pattern matching the dimensions of the physical target using mode 1 (Fig. 2c). FiBREncoder+ resolved a 620 nm line width, corresponding to a 27-fold increase in space-bandwidth product relative to the raw MCF measurement (Fig. 3e). For lensless near-field imaging, the physical target was translated laterally to acquire a STeP multi-frame sequence (Fig. 3f). FiBREncoder+ resolved a 690 nm line width in this configuration (Fig. 3g). At the demonstrated resolution, FiBREncoder+ reconstructed 1,440 × 1,440-pixel images over a $276.5 \times 276.5\ \mu m^2$ field of view at 29 fps, yielding a computational throughput of approximately 60 megapixels per second. FiBREncoder(+) provided more efficient video-rate reconstruction than the compared learning-based networks, with FiBREncoder+ also achieving higher resolution (Fig. 3e,g and Extended Data Fig. 4). At this imaging performance, FiBREncoder+ achieves, to our knowledge, the highest computational throughput among state-of-the-art lensless fiber endoscopes (Fig. 1e and Supplementary Table 1). FiBREncoder+ thus overcomes the computational bottleneck to real-time imaging, shifting the principal constraint to acquisition (Supplementary Note 6).

## Autofluorescence endoscopy for label-free brain tissue imaging

We next applied the same in silico-trained FiBREncoder(+) networks to epi-(auto)fluorescence endoscopy without retraining. The optical setup was reconfigured for near-field endoscopic imaging, with excitation and fluorescence collection through the same 2 m MCF and detection within the calibrated band (Fig. 4a). FiBREncoder+ resolved a 690 nm line width on a fluorescent resolution target (Fig. 4b), matching the resolution achieved in near-field transmission imaging (Fig. 3g). We then assessed long-term calibration stability using the same target. Reconstructions from MCF measurements acquired on day 0 and day 100 remained consistent, demonstrating calibration reuse more than 100 days after a one-time calibration (Fig. 4b,c). These findings support reuse of the FiBRE calibration across the tested acquisition configurations and over time, reinforcing its suitability for clinical fiber endoscopy[18].

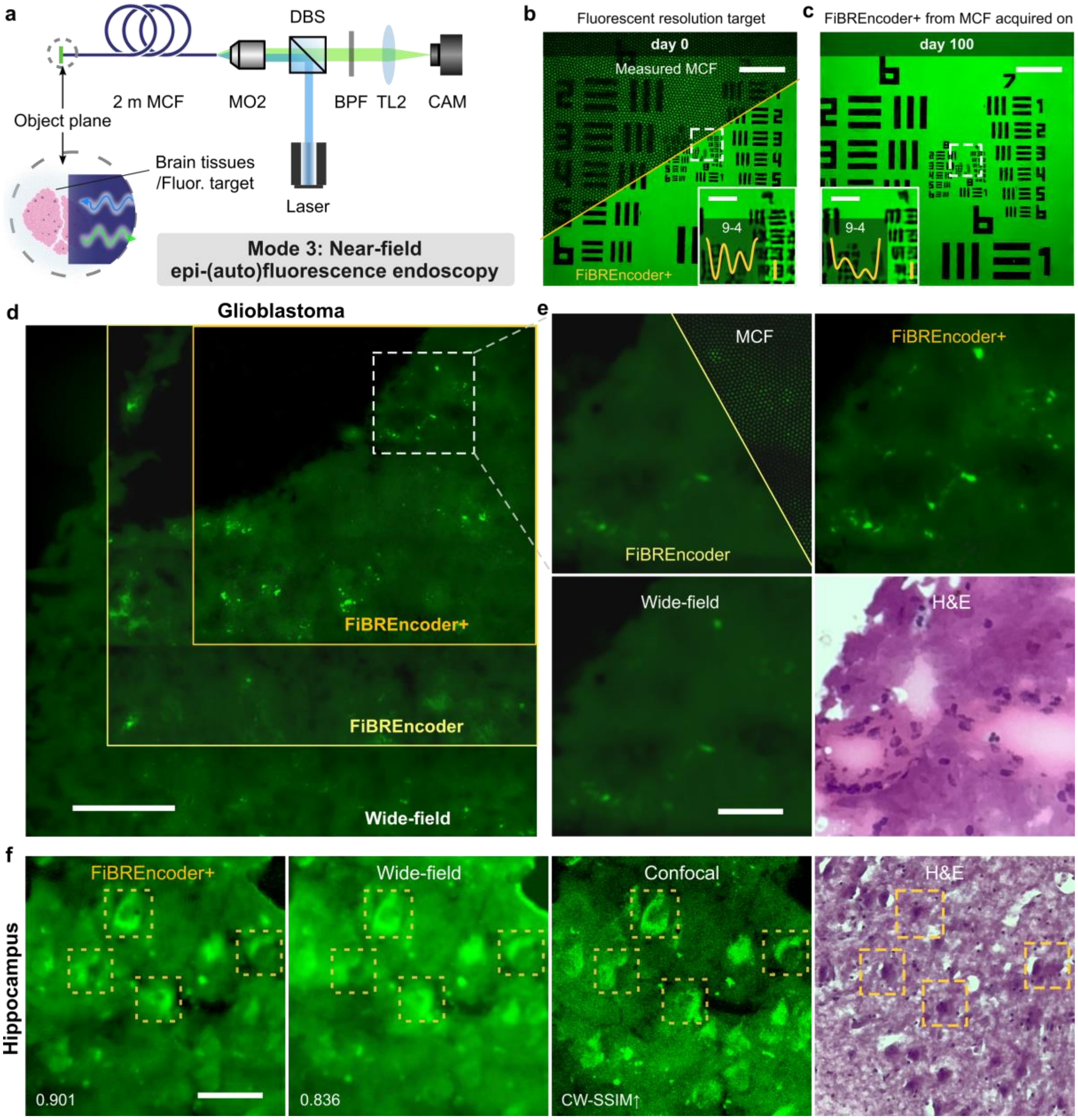

**Fig. 4 | FiBREncoder(+) epi-autofluorescence endoscopy of human brain tissue and long-term system stability.** **a**, Optical setup for near-field epi-(auto)fluorescence endoscopy (mode 3). The 2 m MCF delivers 450 nm laser excitation to the distal sample and collects the emitted (auto)fluorescence. DBS, dichroic beam splitter. **b**,**c**, Long-term system stability validation. FiBREncoder+ reconstructions of the same fluorescent resolution target acquired on day 0 (**b**) and day 100 (**c**), using the same FiBRE calibration and reconstruction network fixed before day 0. Insets, enlarged boxed regions and normalized intensity profiles across Group 9, Element 4 (690 nm line width). **d**, Large-area autofluorescence imaging of human glioblastoma tissue. FiBREncoder(+) reconstructions cover a $1 \times 1$ $mm^2$ field of view assembled from $276.5 \times 276.5$ $\mu m^2$ region of interest acquisitions. Overlaid views compare FiBREncoder and FiBREncoder+, with FiBREncoder+ resolving tissue features more clearly than the wide-field autofluorescence reference (NA = 0.40). **e**, Selected region of interest from **d**, showing the MCF measurement, FiBREncoder and FiBREncoder+ reconstructions, and H&E staining of the consecutive section as a histological

reference. FiBREncoder+ resolves subcellular punctate autofluorescence at the micrometer scale in distinct tissue regions. **f**, Non-tumor human hippocampal tissue imaged by FiBREncoder+, wide-field microscopy (NA = 0.40) and confocal microscopy (NA = 0.45), with H&E staining of the consecutive section. FiBREncoder+ reconstruction shows cytoplasmic autofluorescence surrounding relatively dark intracellular regions (dashed boxes). H&E staining confirms the presence of cells of comparable size and shape in these regions, morphologically suggestive of pyramidal neurons. CW-SSIM values were calculated for the displayed FiBREncoder+ and wide-field images relative to the confocal reference. All reconstructions use mode 3 shown in **a**. Scale bars, 200 µm (**d**), 50 µm (**b**,**c**,**e**,**f**), 10 µm (insets in **b**,**c**).

We next examined tissue autofluorescence imaging. Autofluorescence provides label-free contrast from endogenous tissue fluorophores, but its weak emission challenges the recovery of fine morphology through an MCF. We applied the same reconstruction networks to human glioblastoma tissue without recalibration or retraining (Fig. 4d,e). Across a millimeter-scale field of view assembled from individual region-of-interest acquisitions, FiBREncoder surveyed tissue-wide morphology. FiBREncoder+ resolved finer structures within selected regions (Fig. 4d). This two-tier workflow follows the low- to high-resolution progression of histopathology, supporting region-of-interest selection followed by detailed examination of local morphology. Within a representative region (Fig. 4e), strong honeycomb pixelation obscured morphology in the raw MCF autofluorescence measurement. FiBREncoder recovered coarse structure, whereas FiBREncoder+ resolved dense micron-scale punctate autofluorescence features. These features were more clearly resolved than in wide-field microscopy (Fig. 4e). FiBREncoder+ enables reconstruction of informative autofluorescence contrast at diagnostically relevant resolution[1] from otherwise difficult-to-interpret MCF autofluorescence measurements.

Beyond glioblastoma, we applied FiBREncoder+ to a non-tumor hippocampal region to illustrate cytoarchitecture. Cytoplasmic autofluorescence surrounding relatively dark intracellular regions delineated large somatic profiles (dashed boxes, Fig. 4f). These profiles were more clearly outlined than in wide-field microscopy and consistent with those observed by confocal microscopy. H&E staining of the consecutive section confirmed cells of comparable size and shape in the corresponding regions. Their morphology was suggestive of pyramidal neurons[38]. These observations show that the same reconstruction network preserves distinct morphological features across tumor and non-tumor brain tissues, supported by microscopy and histological references. In a human grade 4 astrocytoma, FiBREncoder+ also resolved dense punctate autofluorescence, providing further evidence of this morphology in high-grade glioma (Supplementary Fig. 4). The reconstructed fine structures were consistent with confocal images and more clearly resolved than in wide-field images, as supported by normalized intensity profiles. The same networks also reconstructed tissue of mouse kidney (Supplementary Fig. 5 and Supplementary Video 4). Neither the autofluorescence modality nor the tissue samples were used for FiBREncoder(+) training.

These results demonstrate that FiBREncoder(+) supports label-free tissue autofluorescence imaging through a 2 m MCF with long-term stability following a single calibration. Across the examined tissues, the same in silico-trained FiBREncoder+ network resolved cellular and subcellular morphological features, supported by microscopy comparisons and H&E histological references. Training entirely on FiBRE simulations of public natural images thus supported label-free assessment of unseen tissues.

## Discussion

FiBREncoder(+) addresses dependence on experimental reconstruction training data in learning-based fiber endoscopy through FiBRE, a calibrated, physics-encoded forward model. FiBRE decouples fiber-specific optical mapping from object prior learning, enabling direct sim-to-real transfer and scalable in silico reconstruction training within the calibrated imaging regime. Using a 2 m MCF of clinically relevant length, FiBREncoder+ resolves informative autofluorescence contrast with subcellular detail from photon-starved measurements of previously unseen brain tissues.

Within a common image formation architecture, FiBRE models fiber-specific optical heterogeneity using differentiable per-core spatial responses without imposing a shared analytical form. Existing physics-informed approaches still require experimental data for reconstruction training or fine-tuning[20,32]. FiBRE encodes the fiber-specific optical mapping in a reusable forward model, enabling scalable object prior learning entirely from simulations. For a given MCF within the calibrated imaging regime, experiments evidence supports reuse of this mapping across objects, acquisition configurations and time. To adapt to distinct MCFs, the model architecture is retained while only fiber-specific parameters are recalibrated. With the optical mapping calibrated, FiBRE generates training pairs from public images, allowing training scale and object diversity to expand independently of further paired experimental acquisition. FiBREncoder+ overcomes the single-frame core-sampling limit through STeP acquisition-reconstruction co-design, exploiting complementary spatial information across displaced frames. This co-design becomes practical through entirely in silico generation of training sequences using FiBRE.

MMF wavefront shaping achieves submicron resolution[4,13] but requires condition-specific recalibration of its phase-sensitive transmission matrix. Ptychographic MCF endoscopy achieves similarly high resolution[14] but remains computationally constrained by per-image iterative optimization. Incoherent MCF imaging offers greater tolerance to mechanical perturbations[18], an advantage for the imaging stability required for clinical deployment. Learning-based MCF reconstruction supports video-rate computation, but its dependence on experimental training data leaves sample availability and cross-domain generalization as persistent challenges[19,20,32]. Building on the simulation foundation provided by FiBRE, FiBREncoder+ achieves more than 3-fold finer resolved line widths than prior learning-based MCF endoscopes. It also delivers orders of magnitude higher output throughput than wavefront-shaping and ptychographic approaches at comparable resolution (Fig. 1e and Supplementary Table 1).

These capabilities support biomedical translation of FiBREncoder(+), while further work is needed for practical deployment. First, validation remains to be extended to in vivo imaging. Physiological motion and photobleaching pose challenges that could be addressed by adapting recently reported strategies[39–41] to FiBREncoder(+). Clinical deployment also requires medical-grade MCF probes and meeting regulatory requirements. Second, video-rate reconstruction addresses the computational bottleneck to high-resolution imaging, but acquisition speed remains constrained by photon availability and hardware performance. Tissue autofluorescence is particularly photon-limited. Targeted optimization could improve acquisition speeds for clinical use (Supplementary Note 6). Third, each MCF requires a one-time calibration before deployment. Its sample independence and demonstrated long-term stability could allow calibration during manufacturing, simplifying device preparation for clinical use. These pathways guide the next steps toward in vivo validation and full system integration.

Beyond reconstruction training, differentiable FiBRE could support inverse fiber-optic design[42,43] and digital twins[44] for virtual endoscope prototyping. FiBREncoder(+) could also be extended to broader biomedical imaging applications, such as multiphoton imaging[1], virtual staining[45] and neuronal activity imaging (Supplementary Video 5). These directions position FiBRE as a physics-encoded simulation foundation for computational fiber optics and a route toward intraoperative, label-free optical biopsy.

# Methods

## Fiber endoscopy system

### Optical multi-core fibers

Two commercially available flexible MCFs were used, comprising Sumita HDIG with an ordered structure and homogeneous optical properties, and Fujikura FIGH-30-650S with a disordered structure and optical heterogeneity. The Sumita HDIG fiber contains approximately 10,000 cores with a mean spacing of 3.8 μm and a mean diameter of 2.0 μm[19,43]. Its cores form a regular hexagonal arrangement with relatively uniform near-Gaussian spatial responses (Extended Data Fig. 2a). Under 450 nm excitation and 525/45 nm detection, strong cladding fluorescence overwhelmed tissue autofluorescence, precluding its use for tissue imaging and disease assessment under these conditions. It was therefore used to evaluate cross-fiber adaptability of the FiBRE forward model.

The Fujikura fiber exhibited minimal fluorescence background under the same conditions and was used for the main autofluorescence experiments. Its disordered core arrangement and spatially varying responses provided heterogeneity for model evaluation (Fig. 1c and Extended Data Fig. 2b). Responses also vary between individual fibers. We used a clinically relevant 2 m-long Fujikura FIGH-30-650S fiber with approximately 30,000 cores, 3.2 μm mean core spacing, 2 μm mean core diameter and 0.39 NA[46]. Supplementary Table 2 summarizes the fiber parameters.

### Optical setup of the endoscopy system

Three imaging modes shared the same proximal collection and detection optics, calibration (mode 1), lensless near-field transmission (mode 2) and epi-(auto)fluorescence endoscopy (mode 3) (Extended Data Fig. 1a). At the proximal end, light emerging from the MCF was collected by a microscope objective (20×, 0.4 NA, Olympus), filtered through a 525/45 nm bandpass filter (FF01-525/45-25, Semrock) and imaged onto a monochrome camera (U3-33F2XLS-M, IDS) through a tube lens (AC254-125-A-ML, Thorlabs). The simple proximal layout minimized optical losses for autofluorescence detection and reduced system complexity for clinical use. The calibrated imaging regime was spatially incoherent intensity imaging within this detection band.

Modes were switched by changing the distal sample configuration and illumination path. In mode 1 (Fig. 2c), public dataset images were displayed on an LED-illuminated digital micromirror device (DMD; DLP4710, Texas Instruments). A tube lens (SWTLU-C, Olympus) and microscope objective (20×, 0.4 NA, Olympus) projected the patterns onto the distal fiber facet. The DMD plane and fiber facet were conjugate, making imaging of projected patterns optically equivalent to near-field imaging at the facet. This mode supported calibration and evaluation of simulation and reconstruction.

In mode 2 (Fig. 3f), a distal green LED illuminated samples from the opposite side, with transmitted light entering the MCF. In mode 3 (Fig. 4a), a proximal 450 nm laser (READY Beam™ ind 2, FISBA) excited distal samples through the MCF, which also collected the fluorescence. Both modes used a lensless near-field configuration, with samples positioned at the distal facet. For tissue imaging, the protective film covering the sample was brought into gentle contact with the facet. The setup was integrated into a compact mobile platform comprising an optical module of the endoscope and a reconstruction computing unit (Extended Data Fig. 5).

## Physics-encoded FiBRE for MCF image formation

FiBRE encodes the physics of multi-core structure and light transport process in its architecture, with calibrated per-core spatial responses and auxiliary corrections for inter-core crosstalk and cladding scattering. We consider an MCF with $N$ cores under the calibrated 525/45 nm detection band. Assuming spatially incoherent imaging and exposure-averaged decorrelation, each core is described by effective intensity-domain spatial responses. Let $\mathbf{y}, \mathbf{x} \in \mathbb{R}^{HW}$ denote the vectorized distal input intensity and proximal output MCF image, respectively, on a global $H \times W$ grid.

### Per-core sparse sampling

The extraction operator $\mathbf{E}^{(i)}$ selects a $p \times p$ input patch centered on core $i$. Within the discretized model, coupling is an inner product with weights $\boldsymbol{\varphi}_{\mathrm{in}}^{(i)}$, approximating zero-shift cross-correlation (denoted $\star$) of the continuous local object $Y_{\mathrm{L}}^{(i)}$ and input response $\Phi_{\mathrm{in}}^{(i)}$:

$$s_{\mathrm{dist}}^{(i)} = \left(\boldsymbol{\varphi}_{\mathrm{in}}^{(i)}\right)^{\top} \mathbf{E}^{(i)} \mathbf{y} \approx \left(Y_{\mathrm{L}}^{(i)} \star \Phi_{\mathrm{in}}^{(i)}\right)(0,0) \tag{2}$$

The proximal power after transmission is

$$s_{\mathrm{prox}}^{(i)} = \eta^{(i)} s_{\mathrm{dist}}^{(i)} = (\tilde{\boldsymbol{\varphi}}_{\mathrm{in}}^{(i)})^{\top} \mathbf{E}^{(i)} \mathbf{y}, \tag{3}$$

where $\tilde{\boldsymbol{\varphi}}_{\mathrm{in}}^{(i)} := \eta^{(i)} \boldsymbol{\varphi}_{\mathrm{in}}^{(i)}$ absorbs the core transmission coefficient $\eta^{(i)}$ into the effective input response.

### Image formation

The proximal power scales the effective output response $\tilde{\boldsymbol{\varphi}}_{\mathrm{out}}^{(i)}$, which the prolongation operator $\mathbf{P}^{(i)}$ places at the core’s global position:

$$\mathbf{x}_{\mathrm{G}}^{(i)} = s_{\mathrm{prox}}^{(i)} \mathbf{P}^{(i)} \tilde{\boldsymbol{\varphi}}_{\mathrm{out}}^{(i)} \tag{4}$$

Summing the core contributions gives

$$\mathbf{x}_{\text{cores}} = \mathbf{A}\mathbf{y}, \qquad \mathbf{A} = \sum_{i=1}^{N} \mathbf{P}^{(i)} \tilde{\boldsymbol{\varphi}}_{\text{out}}^{(i)} \left(\tilde{\boldsymbol{\varphi}}_{\text{in}}^{(i)}\right)^{\top} \mathbf{E}^{(i)} \tag{5}$$

The bound $\text{rank}(\mathbf{A}) \leq N$ reflects the finite number of core-wise sampling channels.

FiBRE adds parameterized corrections for inter-core crosstalk and cladding scattering without prescribing fixed analytical forms, jointly optimizing them with the per-core spatial responses during calibration:

$$\mathbf{x} = \sum_{i=1}^{N} \mathbf{P}^{(i)} \tilde{\boldsymbol{\varphi}}_{\text{out}}^{(i)} \left[\left(\tilde{\boldsymbol{\varphi}}_{\text{in}}^{(i)}\right)^{\top} \mathbf{E}^{(i)} \mathbf{y} + c_{\text{xt}}^{(i)}(\mathbf{q}(\mathbf{y}))\right] + \mathbf{c}_{\text{clad}}(\mathbf{y}) = f(\mathbf{y}; \boldsymbol{\Omega}) \tag{6}$$

Here, $\mathbf{q}(\mathbf{y}) = \left[s_{\text{prox}}^{(1)}, \cdots, s_{\text{prox}}^{(N)}\right]^{\top}$ contains the proximal per-core powers before correction. The functions $c_{\text{xt}}^{(i)}$ and $\mathbf{c}_{\text{clad}}$ account for inter-core crosstalk and cladding scattering, respectively (Supplementary Note 2). Setting both to zero recovers Eq. 5. The calibrated parameters are $\boldsymbol{\Omega} = \left(\left\{\tilde{\boldsymbol{\varphi}}_{\text{in}}^{(i)}, \tilde{\boldsymbol{\varphi}}_{\text{out}}^{(i)}\right\}_{i=1}^{N}, \boldsymbol{\omega}_{\text{xt}}, \boldsymbol{\omega}_{\text{clad}}\right)$, where $\boldsymbol{\omega}_{\text{xt}}$ and $\boldsymbol{\omega}_{\text{clad}}$ parameterize the auxiliary corrections.

For $M$ calibration pairs $(\mathbf{y}_j, \mathbf{x}_j)$ of known inputs and measured MCF images, calibration minimizes the absolute simulation error:

$$J(\boldsymbol{\Omega}) = \frac{1}{MHW} \sum_{j=1}^{M} \sum_{k=1}^{HW} \left| \left[\mathbf{x}_j\right]_k - \left[f\left(\mathbf{y}_j; \boldsymbol{\Omega}\right)\right]_k \right|. \tag{7}$$

Errors are summed over retained pixels and normalized by the total number of global-grid pixels, $MHW$. Gradient-based optimization of the forward model solves

$$\underset{\boldsymbol{\Omega} \in \mathcal{C}}{\text{minimize}}\, J(\boldsymbol{\Omega}) \tag{8}$$

where $\mathcal{C}$ enforces elementwise nonnegativity of the differentiable spatial responses.

For each fiber, calibration pairs are experimentally acquired once by transmitting public dataset images under the calibrated imaging regime (Fig. 2c). The calibration data exclude lens tissue, resolution targets and tissue samples. They were also used to fit the perspective transformation and train baseline reconstruction networks, but not to train FiBREncoder(+). Supplementary Notes 1 and 2 detail the model derivation, assumptions and constraints, and auxiliary corrections, respectively.

## FiBRE calibration

### Calibration data acquisition

Calibration data were acquired using mode 1 (Fig. 2c). For a given MCF, 5,100 patterns cropped from high-resolution Flickr2K images[47] were projected onto the distal fiber facet using a DMD. Each MCF output was averaged over 10 acquisitions and dark-frame corrected using measurements acquired under the same imaging conditions. Each input pattern and corrected MCF image formed one pair. The entire acquisition took approximately 2 hours. Source images were partitioned before cropping to prevent overlap between subsets. Of the 5,100 pairs, 5,000 were used for calibration, 50 for held-out validation and optimization parameter selection, and 50 for in-distribution evaluation of simulation fidelity.

An independent out-of-distribution test set comprised 50 pairs generated by projecting lens tissue autofluorescence images acquired with a separate microscope (Supplementary Fig. 6). Acquisition and preprocessing followed the calibration procedure. This set evaluated simulation generalization to unseen object content. Extended Data Fig. 1b summarizes dataset provenance and use.

## Data preprocessing

For both MCFs, a learnable perspective transformation aligned experimental images with their HR references to establish pixel-wise correspondence despite sparse core sampling (Supplementary Note 7). Its parameters were fitted during calibration data preprocessing, separately from FiBRE parameter optimization, and reused for experimental image registration during preprocessing. Corresponding effective imaging regions were then extracted from each registered MCF images. Raw HR images were projected by the DMD and subsequently mapped to estimates of the corresponding projected intensity distributions using a lookup table for brightness correction (Supplementary Note 8).

Fujikura images additionally underwent fundamental-mode selection based on digital aperture filtering[18]. With core responses dominated by the fundamental mode, the filtering scale was determined from estimated response widths at different effective apertures. The resulting small-aperture-equivalent images were used for FiBRE calibration and spatial response estimation.

The effective calibration regions covered $276.5 \times 276.5\ \mu m^2$ for both MCFs. The Fujikura region contained $1,440 \times 1,440$ pixels and approximately 7,500 cores. The Sumita region contained $1,200 \times 1,200$ pixels and over 6,200 cores.

## Calibration implementation

Approximate core locations were estimated as the maximum intensity pixels within individual core regions, and spatial responses were initialized as Gaussian distributions centered at these positions. FiBRE generated simulated MCF images from brightness-corrected HR inputs (Fig. 2b,c). Its parameters were optimized against preprocessed MCF measurements using the objective and constraints in Eqs. 7 and 8. The calibrated responses provide an effective representation of MCF image formation within the calibrated imaging regime.

Gradients were computed by automatic differentiation in PyTorch. Adaptive parameter updates used bias-corrected exponential moving averages of gradients and their elementwise squares. Optimization settings were selected by monitoring the calibration objective and held-out validation error (Fig. 2d). FiBRE optimization used Python 3.10 and PyTorch 2.0.1 on a workstation with an AMD Ryzen 9 3950X processor and an NVIDIA RTX A6000 GPU. For the 1,440 × 1,440-pixel Fujikura data, 24 calibration pairs were processed per iteration over 20,000 iterations, requiring approximately 60 hours. The initial step size was $5 \times 10^{-5}$, halved every 5,000 iterations. Supplementary Note 1 details initialization and constrained optimization.

## In silico FiBREncoder(+) for MCF image reconstruction

### Reconstruction network formulation

Given the calibrated FiBRE model $\mathbf{x} = f(\mathbf{y}; \mathbf{\Omega})$ (Eq. 6), reconstruction predicts the object $\hat{\mathbf{y}}$ from MCF images. Sparse core sampling makes this inverse problem underdetermined, while inter-core crosstalk further complicates reconstruction. In the autoencoder-like FiBREncoder(+) framework, FiBRE acts as a fixed physical encoder generating simulated MCF inputs, and only the reconstruction decoder $\mathcal{R}^{(+)}$ is trainable.

The decoder comprises frame-specific branches $\mathcal{B}_k$ followed by a shared trunk $\mathcal{T}$ (Extended Data Fig. 3b,c and Supplementary Note 4):

$$\hat{\mathbf{y}} = \mathcal{R}^{(+)}(\{\mathbf{x}_k\}_{k=1}^{K}) = \mathcal{T}\left(\sum_{k=1}^{K} \mathcal{B}_k(\mathbf{x}_k)\right), \qquad \mathbf{x}_k = f(\mathbf{y}_k; \mathbf{\Omega}) \tag{9}$$

Each $\mathcal{B}_k$ is a first-stage U-Net[33] downsampling block with independent parameters. The trunk contains the remaining U-Net layers and a lightweight Vision Mamba[34] module, jointly decoding the summed features. The inputs correspond to sub-core-displaced views $\{\mathbf{y}_k\}_{k=1}^{K}$ of the same object, with the central, undisplaced image $\mathbf{y}$ as the reconstruction target. FiBREncoder+ uses $K = 9$ frames and exploits inter-frame structural correlations through STeP. For $K = 1$, the formulation reduces to FiBREncoder, with $\mathcal{R}(\mathbf{x}) = \mathcal{T}(\mathcal{B}(\mathbf{x}))$.

### In silico training

All FiBREncoder(+) training pairs were generated using the fixed, calibrated FiBRE model, without experimental MCF measurements involved in training. For FiBREncoder+, simulated inputs followed the nine-frame displacement scheme in Extended Data Fig. 3a. The decoder parameters $\mathbf{\Theta}$ were optimized using an $\ell_1$ loss[19,47]:

$$\mathbf{\Theta}^* = \arg\min_{\mathbf{\Theta}} \sum_{j=1}^{M} \left\| \mathbf{y}_j - \mathcal{R}^{(+)}(\{\mathbf{x}_{j,k}\}_{k=1}^{K}; \mathbf{\Theta}) \right\|_1, \qquad \mathbf{x}_{j,k} = f(\mathbf{y}_{j,k}; \mathbf{\Omega}) \tag{10}$$

Training used the same hardware and software as FiBRE calibration, with the following settings for the Fujikura MCF. For both networks, 10,000 HR natural images cropped from public datasets[47–49] were augmented by horizontal and vertical flips and rotations before simulation.

All source images used for in-distribution testing and their derived crops were excluded from training. Both networks used Adam optimizer with a learning rate of $1 \times 10^{-4}$ and a batch size of 16. FiBREncoder was trained for 4 epochs (approximately 12 hours), and FiBREncoder+ for 6 epochs (approximately 40 hours). Supplementary Tables 3 and 4 provide detailed settings for the Fujikura and Sumita networks, respectively.

Two single-frame reconstruction baselines used the same U-Net + EDSR[19,47] architecture (Supplementary Note 4). One was trained on improved idealized simulations (Fig. 3b2), and the other used experimental calibration pairs acquired in mode 1 (Fig. 3b3). For the latter, inputs were preprocessed MCF measurements and targets were the corresponding brightness-corrected HR images.

## Direct inference on experimental data

The trained FiBREncoder(+) decoder was applied directly to experimental MCF measurements without retraining or fine-tuning:

$$\hat{\mathbf{y}}_{\text{expt}} = \mathcal{R}^{(+)}(\{\mathbf{x}_{\text{expt},k}\}_{k=1}^{K}) \tag{11}$$

None of these test objects were used to train FiBREncoder(+). Their experimental measurements from the three imaging modes were used exclusively to evaluate reconstruction generalization and sim-to-real transfer. Acquisition procedures are described below.

For large-area imaging of human glioblastoma tissue (Fig. 4d) and mouse kidney tissue (Supplementary Fig. 5), sequential regions of interest were reconstructed individually and stitched into a $1 \times 1$ $mm^2$ image. Reconstruction throughput is reported in Extended Data Fig. 4a, and system deployment considerations are discussed in Supplementary Note 6.

## STeP strategy for FiBREncoder+ reconstruction

The core-mediated simulation baseline has rank at most $N$, defining the single-frame core-sampling limit. The complete FiBRE model also has effective local rank no greater than $N$ under the threshold conditions specified in Supplementary Note 1. STeP uses acquisition-reconstruction co-design, combining controlled sub-core displacements with joint decoding to overcome this sampling limit. For $K$ frames, the joint core-mediated observation operator has rank at most $KN$. Complementary measurements can raise its rank above $N$, adding constraints to the underdetermined reconstruction problem.

FiBRE generates multi-frame training pairs with prescribed displacements, avoiding acquisition of $K$ experimental frames per training sample. Even under vibration isolation and temperature control, projected images could drift laterally by up to 1 μm over 2 hours, although calibration data with smaller drift were used in this work. During prolonged acquisition of multi-frame training data, such drift can become comparable to the prescribed sub-core displacements and compromise their correspondence, while multi-frame sequence simulation remain unaffected by environmental perturbations.

The nine-frame scheme used a step of half the mean core-to-core spacing. Displacements were implemented by digitally pre-shifting projected patterns in mode 1 and mechanically translating the sample in modes 2 and 3. Frames were acquired sequentially at the prescribed positions.

## MCF image acquisition for reconstruction inference

For each imaging mode, a measurement sequence comprised nine MCF frames acquired using the STeP scheme, with lateral steps of half the mean core-to-core spacing. FiBREncoder used the central frame, whereas FiBREncoder+ used the complete sequence. Dataset provenance and the displacement scheme are summarized in Extended Data Figs. 1b and 3a, respectively.

### Projected test sets

The in-distribution Flickr2K and out-of-distribution lens tissue test sets described above were reused for reconstruction evaluation. For FiBRE simulation fidelity evaluation, only the central, undisplaced HR-MCF pair from each nine-frame group was used. Reconstruction evaluation followed the input selection defined above, with the central HR image serving as the reference for both networks.

An additional out-of-distribution test set comprised 50 negative USAF resolution target patterns projected using mode 1. Their dimensions at the distal fiber facet matched those of the corresponding physical target, enabling resolution assessment under matched pattern dimensions. For all projected test sets, lateral displacements were introduced by digitally pre-shifting each DMD pattern.

### Lensless near-field transmissive imaging

In mode 2, a physical positive USAF resolution target was placed in contact with the distal fiber facet and illuminated by a green LED from the opposite side, with transmitted light entering the MCF. A three-axis motorized stage (LNR25ZFS/M; KST101 controller, Thorlabs) provided long-range positioning, while a two-axis piezo stage (NFL5DP20S/M; KPC101 controller, Thorlabs) generated the prescribed lateral displacements. For each lateral step, the sample was axially retracted to prevent frictional damage, displaced by the piezo stage, and returned to contact with the fiber facet before acquisition. This procedure was used for both near-field transmissive and epi-fluorescence endoscopy.

### Lensless epi-(auto)fluorescence endoscopy

In mode 3, sample positioning and displacement followed the near-field imaging procedure described above. The 2 m Fujikura fiber delivered 450 nm excitation and collected the emitted (auto)fluorescence, with detection within a 525/45 nm band. Measurements included a fluorescence resolution target and autofluorescence from human glioblastoma, grade 4 astrocytoma, human hippocampal and mouse kidney tissues. For weak tissue autofluorescence, five acquisitions were averaged at each position before reconstruction.

A positive fluorescence resolution target (Fig. 4b,c) was prepared by coating the non-patterned back surface of the transmission target used in Fig. 3g with yellow fluorescent highlighter ink. It was compared with a commercial fluorescence target whose finest patterns were Group 8 Element 6, corresponding to a 1.10 µm line width (Supplementary Fig. 7). FiBREncoder+ resolved comparable line widths across their shared pattern range, supporting the custom target despite differences in contrast polarity and fabrication. The custom target extended resolution assessment to Group 9 and finer patterns. During the 100-day stability assessment, the MCF experienced minor bending changes, routine experimental handling and ambient laboratory variations. The FiBRE calibration and reconstruction network remained fixed throughout this interval.

Before reconstruction, all epi-fluorescence MCF measurements underwent background subtraction, registration, cropping and filter-based fundamental-mode selection. Background fluorescence was subtracted using a blank MCF frame acquired without a sample under the same imaging conditions. Registration proceeded in two steps. First, core positions detected using Speeded-Up Robust Features (SURF) were used to estimate similarity transformations correcting small global shifts caused by thermal drift within each acquisition sequence. The aligned sequence was then mapped to the global coordinates of training data using the fixed perspective transformation fitted during calibration data preprocessing. For tissue autofluorescence sequences, photobleaching-induced intensity changes were compensated by histogram matching across frames. Cropping and fundamental-mode selection followed the calibration preprocessing procedure.

## Tissue preparation and H&E staining

Human tissue samples were obtained from patients undergoing routine surgery for the treatment of pharmacoresistant epilepsy or high-grade glioma, with approval from the ethics committee at Dresden University Hospital (EK 323122008) and informed consent from all participants. Samples were fixed in formalin, cryoprotected sequentially in 10% and 30% sucrose solutions, embedded in cryomedia and stored at −80 °C until cryosectioning. Consecutive cryosections were prepared for label-free imaging and H&E histological assessment. Label-free imaging comprised MCF endoscopy, wide-field microscopy and confocal microscopy. After thawing, the section designated for imaging was rehydrated with phosphate-buffered saline (PBS) and covered with a 0.5 µm non-fluorescent film (PET FI 13000, Flexiso). The film protected the tissue from direct fiber contact and served to prevent fiber contamination and cross-contamination between samples. Reconstruction targeted the effective tissue autofluorescence intensity image of tissue formed at the distal facet.

For H&E staining, cryosections were incubated in Mayer’s hematoxylin/hemalum for 2 min, briefly destained in 0.1% HCl-absolute ethanol solution, and washed in distilled water for 2 min. They were counterstained with eosin (1% eosin G in 80% ethanol) for 1 min, dehydrated through graded ethanol concentrations, cleared in xylene, and coverslipped using Entellan mounting medium. Cytoplasmic autofluorescence and H&E nuclear staining provided complementary morphological information. Histological correspondence was assessed regionally through cytoarchitecture and cellular distribution.

## Reference microscopy

Endoscopic reconstructions were compared with wide-field and confocal autofluorescence images of the same tissue region. All three modalities used blue excitation and overlapping green detection bands, supporting morphological comparison. Signals were expected to arise mainly from flavins, lipofuscin and related lipopigments. Flavins contribute diffuse fluorescence, with excitation spanning 450-488 nm and emission peaks around 510-530 nm. Lipofuscin has broader blue-green excitation and emission around 500-650 nm and is associated with bright intracellular puncta in brain tissue.

### Wide-field autofluorescence microscopy

Wide-field autofluorescence microscopy was integrated into the endoscopy setup to provide reference images (Supplementary Fig. 6). The same fiber delivered 450 nm excitation to the tissue. Autofluorescence was collected from the opposite side using an objective (20×, 0.40 NA, Olympus) and detected through a 525/45 nm bandpass filter.

### Confocal autofluorescence microscopy

Confocal images were acquired using a Zeiss Axio Observer Z1 microscope with 488 nm excitation, a water-immersion objective (10×, 0.45 NA, C-Apochromat 10x/0.45 W, Zeiss) and detection over 500-550 nm. Projections of axial image stacks served as confocal references.

Complex wavelet structural similarity (CW-SSIM) was used to compare the FiBREncoder+ and wide-field images shown in Fig. 4f against the corresponding confocal reference. CW-SSIM tolerates small geometric differences and is robust at low local signal-to-noise ratios[50], supporting quantitative comparison of biological images across imaging modalities.

## Data availability

Calcium imaging data of mouse neuronal activity for Supplementary Video 5 is from Neurofinder (https://github.com/CodeNeuro/neurofinder). NRK-TSPAN4-GFP migrasome data for Supplementary Video 6 was obtained from https://doi.org/10.1038/cr.2014.135. Other data that are generated and presented in Figs. 1-4, Extended Data Figs. 1-5, Supplementary Figs. 1-14, Supplementary Tables 1-5, and Supplementary Videos 1-4 in this study are available upon request.

## Code availability

The custom code used for FiBRE simulation model and FiBREncoder(+) reconstruction in this study is available from https://github.com/tijue-wang/FiBREncoder/.

## Acknowledgement

The authors thank Dr. Nektarios Koukourakis and Maron Dolling for their support with confocal microscopy, neongrau for providing the graphical rendering (Extended Data Fig. 5a), and Buwei Dong for supporting preparation of the supplementary videos. The project (ShinePath; 100778365) is co-funded by the European Union and co-financed from tax revenues on the basis of the budget adopted by the Saxon State Parliament, and the work was supported by grants from the Else Kröner Fresenius Center.

## Contributions

J.C., R.K. and J.D. initiated this project and supervised the research. T.W. designed and carried out the methodology and investigations under the instruction of R.K. T.W. analyzed data and composed the figures and videos. T.W. developed the Matlab and Python code, performed simulations, network training, and processed relevant imaging data. S.R. and W.P. collected samples, and T.L., L.G. and O.U. performed tissue preparation, H&E staining and histopathology analysis. T.W. wrote the manuscript, with input from all authors. All authors discussed the results and commented on the manuscript.

## Disclosures

The authors declare no competing interests.

# Extended figures

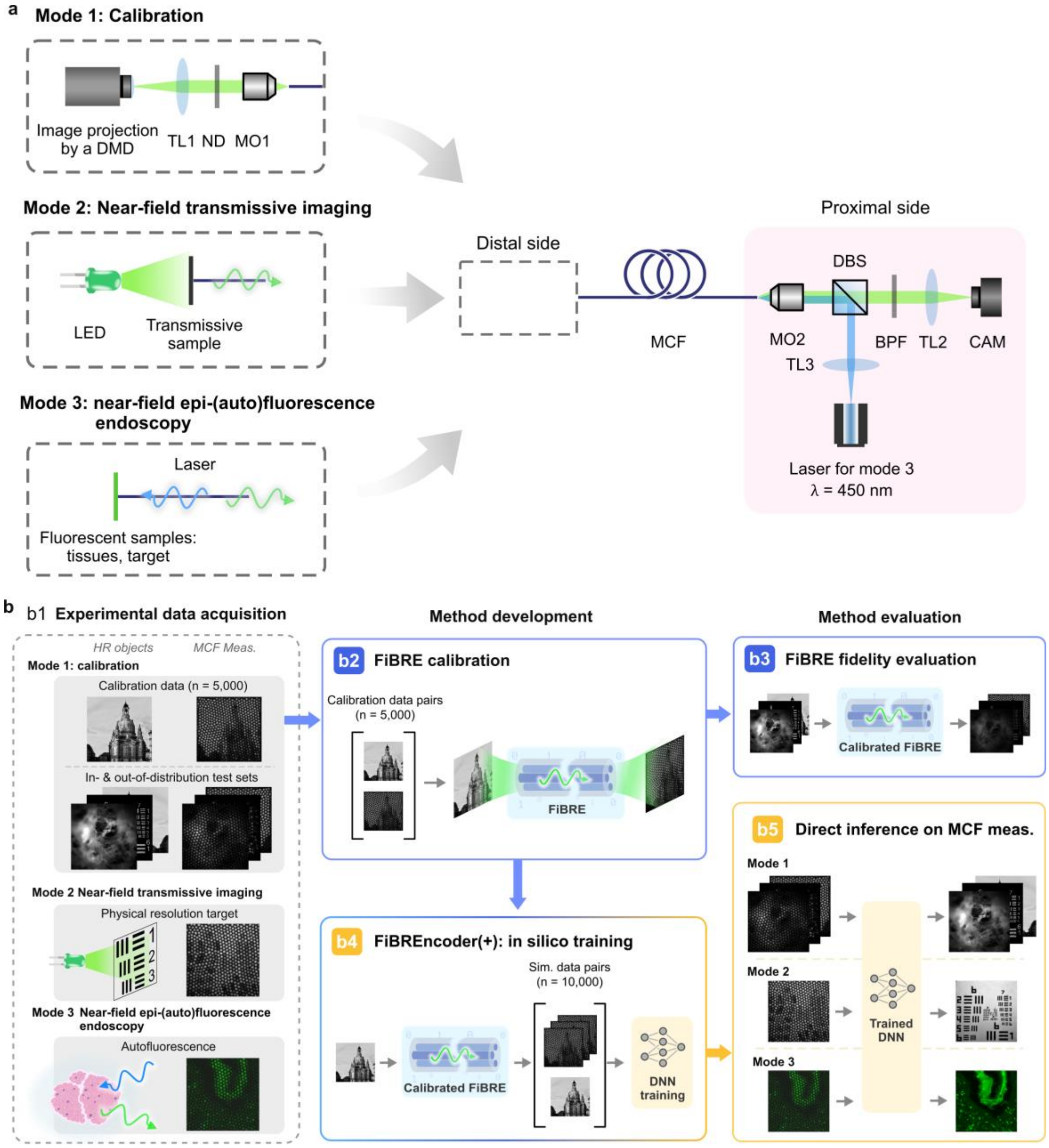

**Extended Data Fig. 1 | Data acquisition and provenance for FiBREncoder(+). a,** Optical setup for FiBREncoder(+) endoscopy, reconfigured by switching distal optics and illumination path to support calibration (mode 1), lensless near-field transmission imaging (mode 2) and epi-(auto)fluorescence endoscopy (mode 3), all using the same MCF. **b**, Data provenance from acquisition through FiBRE calibration, in silico training and inference. b1, Data acquired in the three imaging modes; b2, FiBRE calibration using paired HR images and MCF measurements acquired in calibration mode (mode 1); b3, FiBRE simulation fidelity evaluation on in-distribution and out-of-distribution test sets; b4, Entirely in silico network training using public HR images paired with their FiBRE-simulated MCF images; b5, Direct inference on experimental MCF measurements from the three imaging modes (mode 2 and 3). Experimental MCF measurements were not used to train the reconstruction networks in FiBREncoder(+).

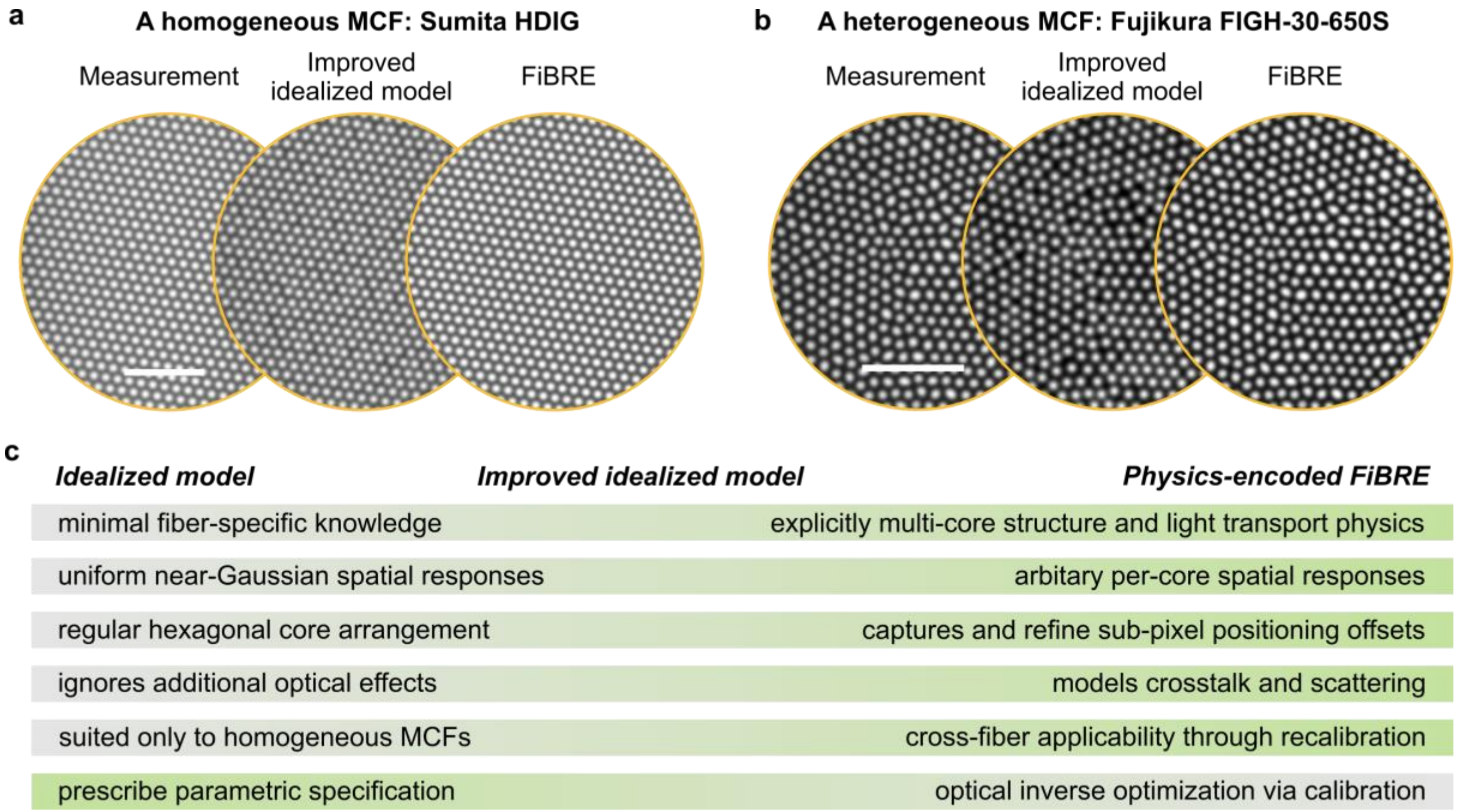

**Extended Data Fig. 2 | MCF structural and optical heterogeneity, and comparison of image formation models.** **a**, Measured facet intensity of a homogeneous MCF with a regular core arrangement and relatively uniform near-Gaussian responses (Sumita HDIG), compared with simulations from the improved idealized model and FiBRE. **b**, Same layout as in a for a MCF with an irregular core arrangement and optical heterogeneity (Fujikura FIGH-30-650S). For both MCFs, the improved idealized model uses pixel-level core positions and identical Gaussian responses across cores, without accounting for subpixel core positions or core-to-core differences in spatial responses. **c**, Comparison of the idealized model, improved idealized model and FiBRE in terms of physical assumptions, parameterization and adaptability across structurally distinct MCFs. Scale bars, 25 μm.

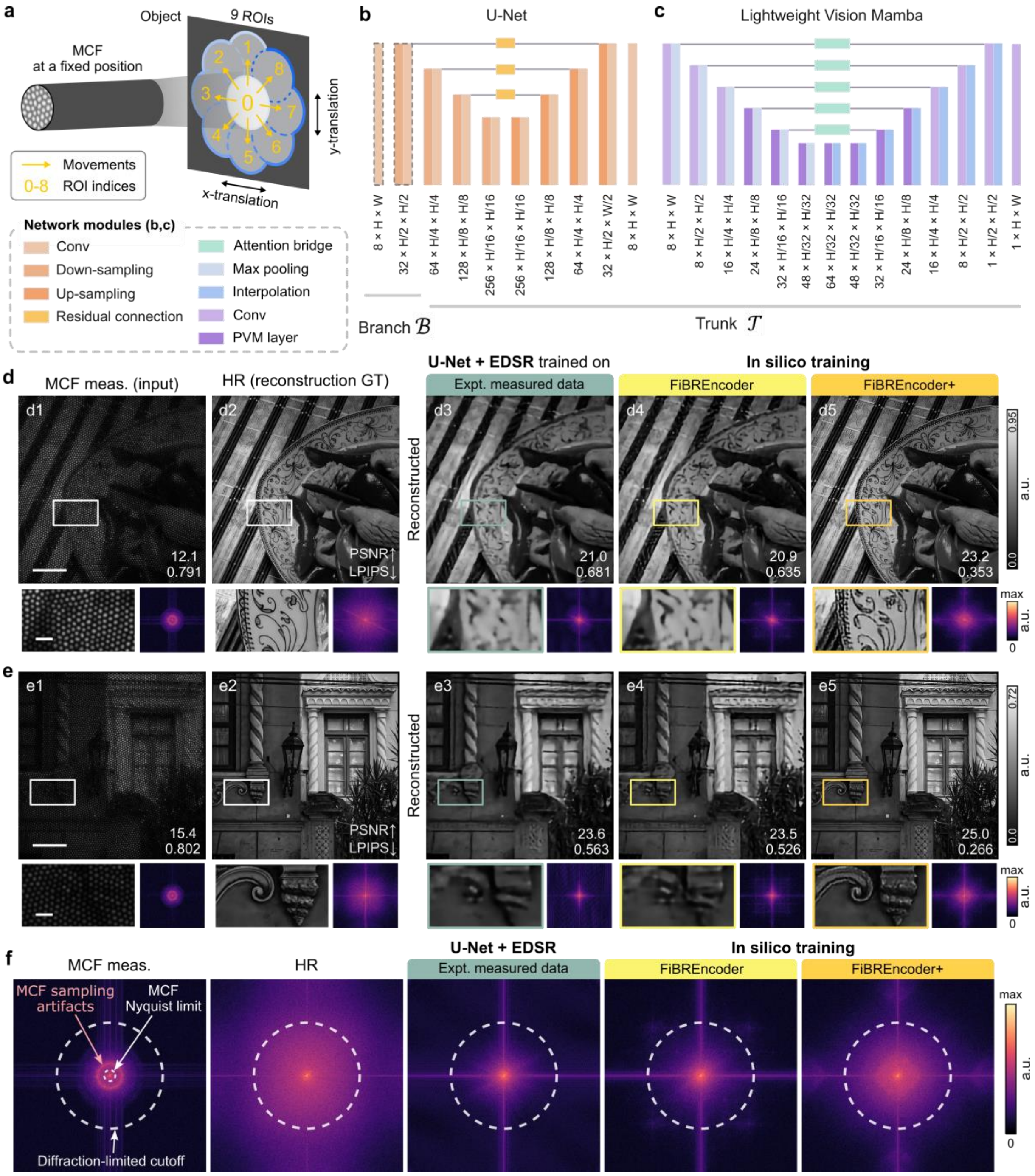

**Extended Data Fig. 3 | Reconstruction network architecture and analysis in FiBREncoder(+) for the heterogeneous MCF (Fujikura FIGH-30-650S).** **a**, Multi-frame MCF acquisition for FiBREncoder+, with nine sub-core object displacements and acquisitions implemented using digital projection or mechanical translation. **b**,**c**, Reconstruction network architecture consisting of a U-Net followed by a lightweight Vision Mamba module. In FiBREncoder+, nine branch modules $\mathcal{B}_k$, each comprising an independently parameterized first-stage U-Net downsampling block, process the nine input frames. Their features are summed elementwise and decoded by the trunk $\mathcal{T}$, comprising the remaining U-Net layers and Vision Mamba, to reconstruct the HR image. **d**, Representative reconstruction of an in-distribution Flickr2K image. d1, MCF measurement; d2, HR reference; d3, reconstruction using U-Net + EDSR trained on experimental MCF measurements; d4,d5, FiBREncoder and FiBREncoder+ reconstructions. Insets show enlarged boxed regions;

Fourier spectra are shown for d1–d5. **e**, As in **d**, for a second Flickr2K example. **f**, Fourier domain analysis of the HR reference, MCF measurement, and reconstructions. The core-sampling Nyquist frequency lies below the optical diffraction cutoff. U-Net + EDSR and FiBREncoder recover spatial frequencies up to the single-frame core-sampling limit. FiBREncoder+ reconstructions show greater content of high spatial frequency beyond the single-frame core-sampling scale than single-frame methods, supporting finer spatial information reconstruction in **d**,**e**. Scale bars, 50 μm (**d**,**e**), 10 μm (insets in **d**,**e**).

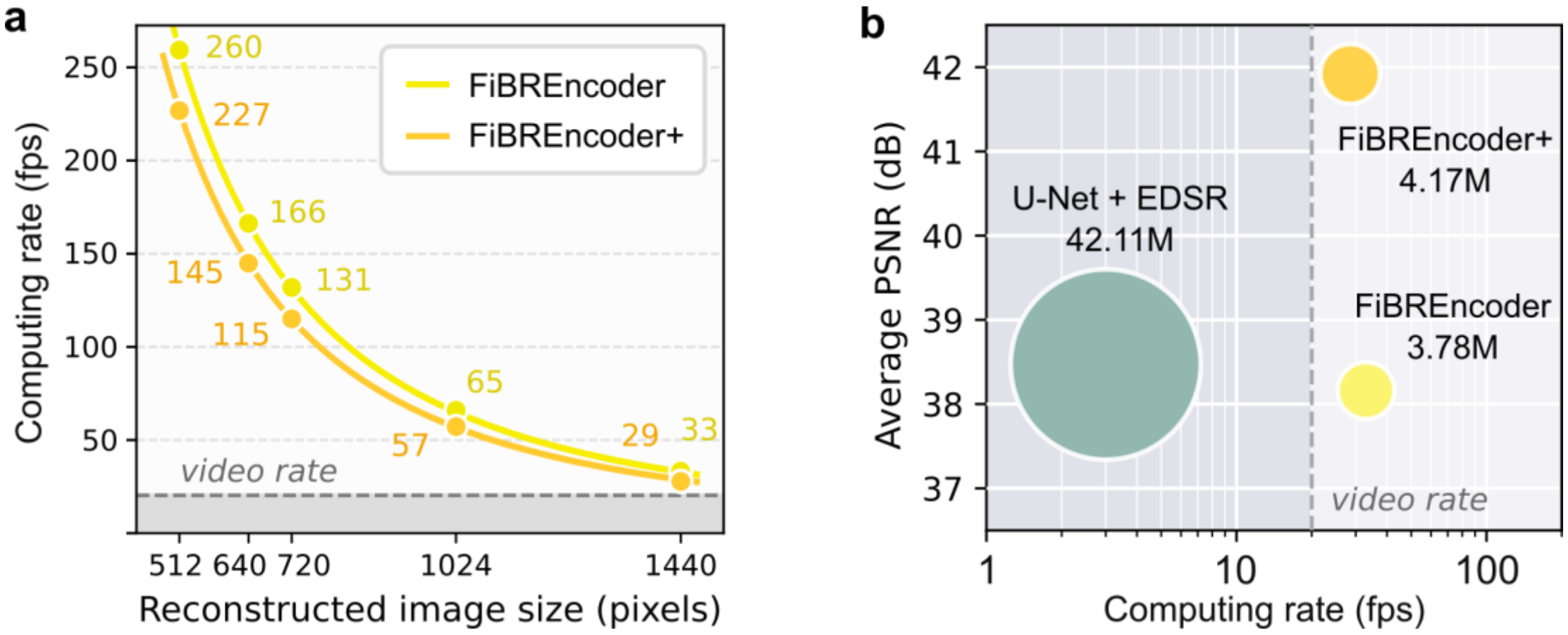

**Extended Data Fig. 4 | Computational performance of FiBREncoder(+) and comparison across reconstruction networks.** **a**, Inference speed versus output image size for FiBREncoder and FiBREncoder+, both achieving video-rate reconstruction at output sizes up to 1,440 × 1,440 pixels. **b**, Comparison of reconstruction PSNR and inference speed across reconstruction frameworks for 1,440 × 1,440-pixel outputs on the Fujikura lens tissue test set. Marker size indicates the number of network parameters.

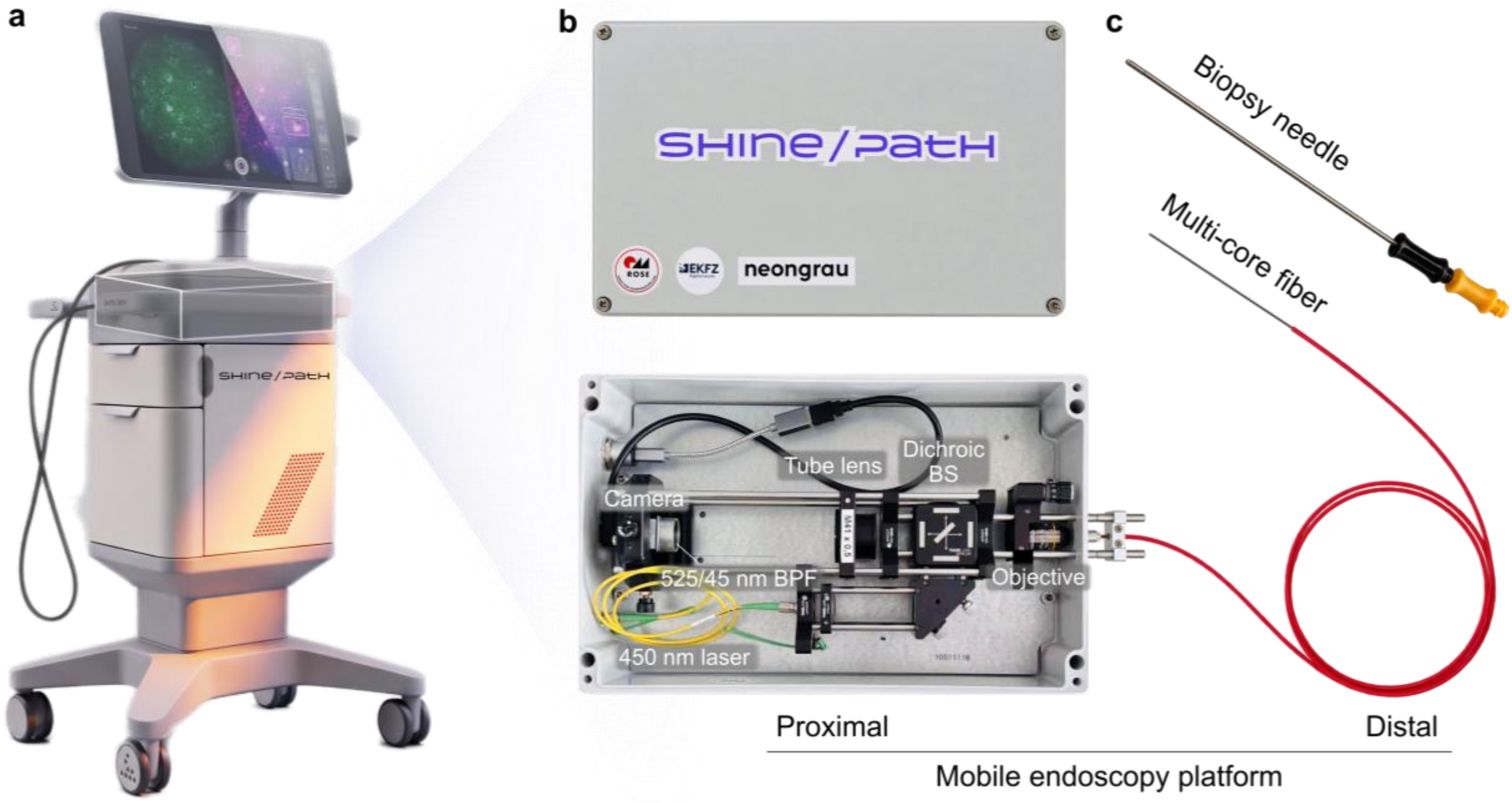

**Extended Data Fig. 5 | A compact, mobile FiBREncoder(+) endoscopy platform.** **a**, FiBREncoder(+) integrated on a mobile cart with an optical module and a high-performance computing unit designed to support real-time reconstruction. The platform retains the benchtop design of the optical setup and reconstruction algorithms, providing a basis for comparable imaging performance in a transportable configuration. **b**, Photograph of the epi-autofluorescence optical module integrated into a compact enclosure. **c**, Photographs of the MCF and biopsy needle, shown separately as components of the optical biopsy probe. This platform integration represents a step toward label-free intraoperative diagnosis.